%% file: main.tex
\documentclass[sigconf,9pt]{acmart}

\copyrightyear{2026}
\acmYear{2026}
\setcopyright{cc}
\setcctype{by}
\acmConference[WoAIS '26]{Workshop on AI and Serverless }{December 14--18, 2026}{Tarragona, Spain}
\acmBooktitle{Workshop on AI and Serverless (WoAIS '26), December 14--18, 2026, Tarragona, Spain}
\acmDOI{10.1145/3861043.3861053}
\acmISBN{979-8-4007-3108-2/2026/12}

\usepackage{booktabs}
\usepackage{multirow}
\usepackage{float}
\usepackage{xspace}
\usepackage[capitalize,noabbrev]{cleveref}

\input{macros}

\makeatletter
\patchcmd{\@mktitle@iii}{\par\bigskip}{\par\bigskip\vskip 4pt}{}{}
\pretocmd{\@mkabstract}{\vspace{4pt}}{}{}
\makeatother

\begin{document}

\title{Dependency-Aware Task Decomposition and Parallel Multi-LLM Execution on Serverless Workflows}

\author{Jackson Beem}
\affiliation{%
  \institution{Oakland University}
  \city{Rochester}
  \state{Michigan}
  \country{USA}}
\email{jacksonbeem@oakland.edu}

\author{Amine Barrak}
\affiliation{%
  \institution{Oakland University}
  \city{Rochester}
  \state{Michigan}
  \country{USA}}
\email{aminebarrak@oakland.edu}

\input{sections/00-abstract}



\maketitle

\input{sections/01-introduction}
\input{sections/03-approach}
\input{sections/04-methodology}
\input{sections/05-results}
\input{sections/06-conclusion}

\bibliographystyle{ACM-Reference-Format}
\bibliography{references}

\end{document}

%% file: macros.tex
\newcommand{\sys}{\textsc{RouteFlow}\xspace}   
\newcommand{\Bzero}{\textsf{B0}\xspace}
\newcommand{\Aone}{\textsf{A1}\xspace}

\newcommand{\longcot}{LongCoT\xspace}

\newcommand{\pred}{\operatorname{pred}}

\usepackage{xcolor}

\newcommand{\PSon}{\textsf{P-Sonnet}\xspace}
\newcommand{\PDs}{\textsf{P-DeepSeek}\xspace}

%% file: sections/00-abstract.tex
\begin{abstract}
Complex LLM tasks are increasingly solved by splitting them into dependent
subtasks, yet these subtasks are usually executed sequentially by a single
strong model. This inflates latency, since independent subtasks wait on one
another, and cost, since simple subtasks are over-provisioned with an
expensive model. We present \sys, a serverless framework that decomposes a
task into a dependency graph, assigns each subtask to a strong, medium or
lightweight LLM according to the type of computation it performs, and executes the graph as a serverless
workflow in which independent subtasks run in parallel. We evaluate \sys on
100 \longcot chemistry problems of easy, medium and hard difficulty, using
each problem's own decomposition, against two baselines that use GPT-5.2
for every subtask, one sequential and one parallel.
Running independent subtasks in parallel reduces end-to-end latency by 22\%.
Also assigning simpler subtasks to the medium and lightweight models raises
the speedup to $1.47\times$ over sequential execution and reduces cost by
7--9\% compared with the parallel baseline and by 2--4\% compared with the
sequential one, while solving about as many tasks (15--16 of 100 in every
configuration).
\end{abstract}

%% file: sections/01-introduction.tex
\section{Introduction}
\label{sec:intro}

\begin{figure*}[t]
  \centering
  \includegraphics[width=\textwidth]{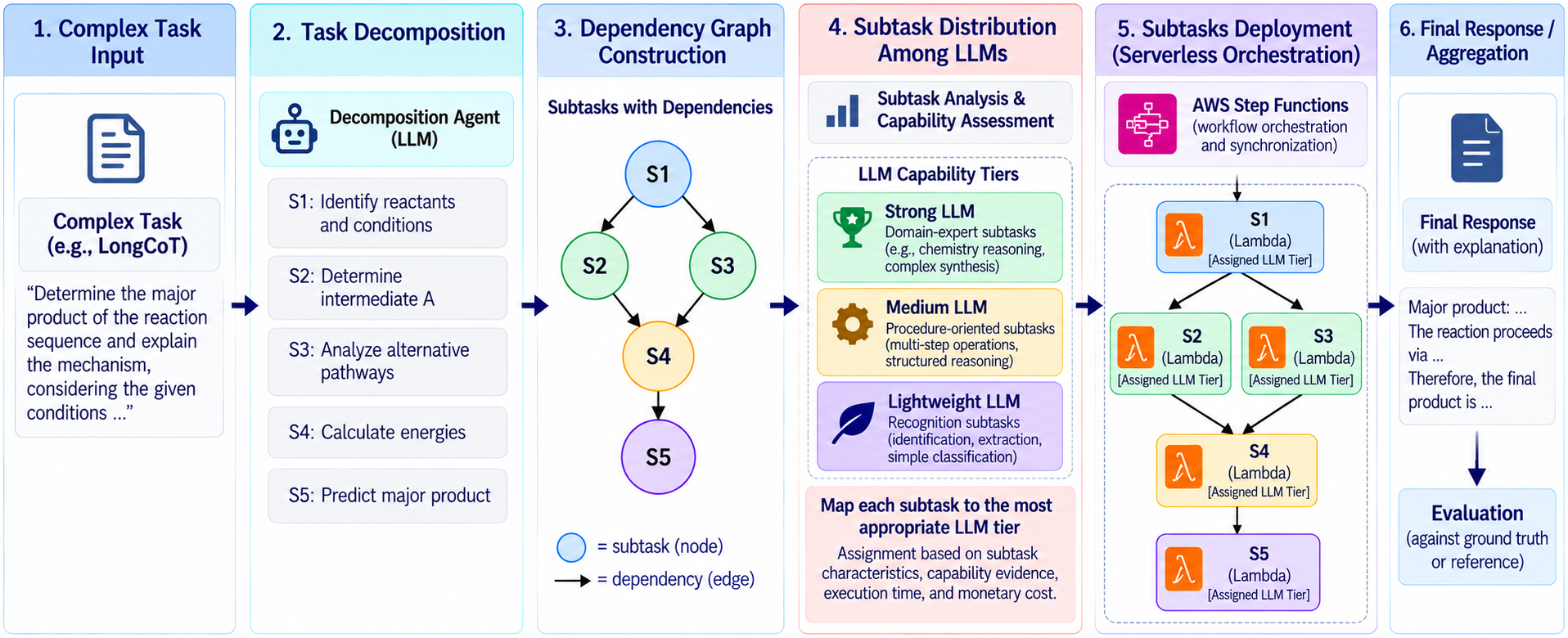}
  \caption{Overview of \sys. \textbf{(1)}~A complex task enters the system.
  \textbf{(2)}~A decomposition agent splits it into subtasks.
  \textbf{(3)}~Their dependencies are assembled into a DAG.
  \textbf{(4)}~Each subtask is analyzed and mapped to a strong, medium or
  lightweight LLM tier according to its type. \textbf{(5)}~A serverless
  workflow (here AWS Step Functions) deploys the DAG, running every subtask in
  its own function (AWS Lambda) bound to its assigned tier, with independent
  subtasks in parallel. \textbf{(6)}~The
  final subtask aggregates its inputs into the final response, which is
  evaluated against the reference answer.}
  \Description{A six-panel pipeline from left to right. Panel 1, Complex Task
  Input, shows an example LongCoT chemistry question. Panel 2, Task
  Decomposition, shows a decomposition agent producing subtasks S1 to S5.
  Panel 3, Dependency Graph Construction, shows S1 fanning out to S2 and S3,
  which join at S4, followed by S5. Panel 4, Subtask Distribution Among LLMs,
  shows subtask analysis and three capability tiers: strong LLM for
  domain-expert subtasks, medium LLM for procedure-oriented subtasks, and
  lightweight LLM for recognition subtasks. Panel 5, Subtasks Deployment,
  shows AWS Step Functions orchestrating one Lambda function per subtask,
  each with an assigned LLM tier. Panel 6, Final Response and Aggregation,
  shows the final answer with explanation and its evaluation against the
  reference.}
  \label{fig:overview}
\end{figure*}

Large language models (LLMs) are increasingly used to solve complex tasks
that require planning and reasoning over many steps.
Asking a single model to solve such a task in one pass is unreliable: models
solve compositional problems far less accurately than their individual
steps, and early errors compound through later ones~\cite{dziri2023faith}.
The established remedy is to decompose the task into
simpler subtasks, each solved by a separate model
call~\cite{khot2023decomposed}. A single
request thus becomes a workflow of many dependent LLM invocations, a
\emph{compound AI system}~\cite{zaharia2024compound}, and executing this
workflow efficiently becomes a systems problem.

Today, such workflows are typically executed one subtask after another, with
the same strong model for every subtask. This is wasteful in two ways. First,
it inflates latency. Each invocation is expensive, since reasoning models
trade generated tokens for
accuracy~\cite{snell2025testtime}, so sequential execution
takes as long as the \emph{sum} of all subtasks. Yet the subtasks rarely form
a simple chain: some depend on earlier results, while others are independent
and could run concurrently. Second, it
over-provisions most subtasks. Subtasks differ widely in difficulty:
extracting a value or checking a simple condition is far easier than
multi-step domain reasoning, yet a single model must be strong enough for the hardest subtask
and therefore pays frontier prices and frontier latency for all the others,
the LLM analogue of over-provisioning resources in the cloud.

Each of these inefficiencies has been studied on its own, and our approach
builds on both lines of work. To reduce latency, LLMCompiler~\cite{kim2024llmcompiler}
plans a task as a graph of function calls and executes independent calls
concurrently, and Parrot~\cite{lin2024parrot} exploits the dependencies
between the LLM requests of an application to schedule them together. We
adopt their dependency-graph execution model, but these systems run on a
dedicated, always-on serving stack and use a single model throughout. To
reduce cost, LLM routers and
cascades~\cite{chen2023frugalgpt,ong2024routellm,barrak2025cargo} show
that many requests can be served by cheaper models without loss of quality,
and LLMSelector~\cite{chen2025llmselector}
shows that choosing a model per module of a compound system outperforms using
the best model everywhere. We adopt this right-sizing principle, but apply it
per subtask of a task-specific dependency graph and combine it with parallel
execution, which these approaches do not consider. The two mechanisms pull
in different directions: parallelism reduces latency but not model cost, while
routing reduces cost at the risk that an error in a downgraded subtask
propagates to all subtasks using its result, as in
multi-agent LLM pipelines~\cite{barrak2025traceability}.

The missing piece is an execution substrate that is parallel, elastic and
heterogeneous at the granularity of a single subtask. We argue that
serverless computing~\cite{jonas2019cloud}
is a natural fit. The fan-out of a task graph is bursty and
short-lived, and function-as-a-service platforms scale out to one worker per
ready subtask and bill only while it runs; Wukong~\cite{carver2020wukong}
has shown that cloud functions can execute
fine-grained parallel task graphs without provisioning a cluster, and
partitioning a workload across many functions, as we do per subtask, lets
serverless systems scale beyond a single function's memory and time
limits~\cite{barrak2026gradsharding}. Serverless
workflow orchestrators, such as AWS Step Functions~\cite{aws-stepfunctions}
and Azure Durable Functions, provide
dependency ordering, parallel branches, fan-in synchronization and retries.
Moreover, every function is configured independently and can call a
different model, which turns per-subtask model selection into a deployment
decision. This differs from serverless LLM serving systems such as
ServerlessLLM~\cite{fu2024serverlessllm}, which run model inference inside
functions; ours only call model APIs, several per task.

Building on these works, we present \sys (\cref{fig:overview}), a
serverless orchestration approach for complex LLM tasks. \sys decomposes a
task into subtasks and organizes them as a dependency graph; routes each
subtask to a strong, medium or lightweight LLM by analyzing the type of
computation it performs; and executes the graph as a serverless workflow in
which independent subtasks run concurrently in separate functions. We
implement \sys on AWS Lambda and Step Functions and evaluate it on 100
\longcot chemistry tasks of easy, medium and hard difficulty, using the
decomposition that each task declares, against two baselines that use
GPT-5.2 for every subtask, one sequential and one parallel. A structural
analysis of these tasks shows that parallelism alone bounds the ideal speedup
at $1.57\times$ on average, which motivates combining it with routing.
Parallel execution alone reduces latency by 22\%, and
routing increases the speedup to $1.47\times$ and reduces cost by 7--9\%
relative to the parallel baseline (2--4\% relative to sequential execution),
without a measurable loss in accuracy.

In summary, this paper makes the following contributions:
\begin{itemize}
  \item We propose \sys, an approach that combines dependency-aware serverless
  execution with rule-based routing of subtasks to LLM tiers.
  \item We build a validated, difficulty-stratified cohort of 100 \longcot
  chemistry tasks with extracted dependency graphs, and analyze the speedup
  that parallelism alone can deliver.
  \item We evaluate \sys on AWS Lambda and Step Functions, isolating the
  contributions of parallelism and of routing to latency, cost and accuracy.
\end{itemize}
The code, task cohort, routing rules and run data are available in our
replication package.\footnote{\url{https://zenodo.org/records/23069087}}

%% file: sections/03-approach.tex
\section{Proposed Approach: \sys}
\label{sec:design}

\sys turns one monolithic LLM call into a routed, parallel serverless
workflow in six stages (\cref{fig:overview}). Stages~1--4 \emph{plan}: they
run once per task and produce a DAG with a model tier per subtask, off the
critical path. Stages~5--6 \emph{execute} the plan and assemble the answer.

\subsection{Stage 1: Complex Task Input}
\label{sec:design:input}
The input is a self-contained problem statement, e.g., a \longcot chemistry
problem such as ``determine the major product of the reaction sequence and
explain the mechanism'' (\cref{sec:dataset}). Submitting it starts one
workflow execution and records its start time.

\subsection{Stage 2: Task Decomposition}
\label{sec:design:decomp}
A \emph{decomposition agent}, itself an LLM, rewrites the task as subtasks
$s_1,\dots,s_N$, each with a self-contained instruction (e.g., ``determine
intermediate A''), an output format, and the subtasks whose results it
needs; references to unknown subtasks are rejected. For the evaluation we
\emph{bypass} the agent and use the decomposition that each \longcot problem
declares, extracted and validated as described in \cref{sec:dataset}, so
that differences between configurations stem from execution and routing
alone.

\subsection{Stage 3: Dependency Graph Construction}
\label{sec:design:dag}
The declared inputs become the edges of a directed acyclic graph
$G=(S,E)$ over the subtasks $S=\{s_1,\dots,s_N\}$: $(s_i,s_j)\in E$ if $s_j$
consumes the output of $s_i$, and $\pred(s)$ denotes the direct predecessors
of $s$. In the example of \cref{fig:overview}, S2 and S3 both need S1, S4
needs S2 and S3, and S5 needs S4. The builder checks that $G$ is acyclic and
has a single sink $s_{\text{final}}$, whose output answers the task, and
annotates it with the quantities that later stages use. The \emph{level}
$\ell(s)$ of a subtask is the number of subtasks on the longest dependency
path that ends at $s$ (subtasks without predecessors have level 1). The
\emph{depth} $D=\max_s \ell(s)$ is thus the number of subtasks on the
longest path of $G$, and the \emph{width} $W$ is the largest number of
subtasks that share a level. If all subtasks took equal time, the \emph{ideal
speedup} $S^{*}$ that parallelism alone could achieve over sequential execution is
the work/span ratio~\cite{brent1974parallel}
\begin{equation}
  S^{*} \;=\; N/D ,
  \label{eq:bound}
\end{equation}
where $N$ is the number of subtasks and $D$ the depth: a sequential run
executes the $N$ subtasks one after another, whereas a parallel run can
execute all subtasks of a level together and needs only $D$ rounds.
$S^{*}$ is thus a structural reference rather than a hard bound: when subtask
times differ, and in particular when some subtasks run on faster models, the
measured speedup can exceed it.
Edges implied by a longer path (i.e., removed by
a transitive reduction) are \emph{kept}: they do not change the schedule, but
they are references in the problem text, so the consumer must see
that output verbatim. Each subtask's prompt is thus fully determined by the
graph: the task preamble, its own instruction, and the outputs of
$\pred(s)$.

\subsection{Stage 4: Subtask Distribution Among LLMs}
\label{sec:design:routing}
Stage~4 decides, for every subtask, which of three LLM tiers executes it
(\cref{fig:overview}):
\begin{itemize}
  \item \emph{Strong LLM} for \emph{domain-expert} subtasks, whose answer
  requires specialist reasoning, e.g., predicting a reaction product or
  computing a graph-theoretic descriptor of a molecule;
  \item \emph{Medium LLM} for \emph{procedure-oriented} subtasks that apply a
  known rule or formula step by step, e.g., counting implicit hydrogens or
  checking Lipinski's rules;
  \item \emph{Lightweight LLM} for \emph{recognition} subtasks, e.g., deciding
  whether a molecule contains a given functional group or substructure.
\end{itemize}
The decision is made by \emph{analyzing the subtask type}, not by scoring
models at run time.

\paragraph{Subtask analysis.} The router reads what a subtask
\emph{computes} rather than how it is phrased. \longcot instructions are
templated, so their verbs (``select the molecule with the \dots'') are
boilerplate, while the property they name (Wiener index, implicit hydrogens,
reaction product, \dots) determines the difficulty. The router therefore
holds an ordered list of 41 chemistry properties, each with a pattern
and a base tier, and assigns a subtask the tier of the first property
its instruction matches (\cref{tab:tiers}). Specific patterns precede generic
ones that they contain; for instance, ``graph center'' is tested before
``eccentricity'', which graph-center instructions also mention.

\begin{table}[t]
  \centering
  \small
  \caption{Routing rules of Stage~4: base tier by subtask property
  (examples from the 41 rules) and the two tier modifiers.}
  \label{tab:tiers}
  \setlength{\tabcolsep}{3pt}
  \begin{tabular}{@{}lp{0.72\columnwidth}@{}}
    \toprule
    Tier & Example properties (subtask type) \\
    \midrule
    Strong & reaction product; Wiener index, eccentricity, graph center,
             topological diameter; maximum common subgraph; Balaban $J$;
             Morgan fingerprints; rotatable bonds; protein dihedral angles \\
    Medium & implicit/total hydrogens; heavy atoms, heteroatoms, double bonds;
             aromatic/aliphatic ring counts; formal charge; degree of
             unsaturation; Lipinski rules; empirical formula; SMILES
             equivalence; protein secondary structure \\
    Light  & substructure presence; functional-group selection; condition on
             a previous answer \\
    \midrule
    \multicolumn{2}{@{}p{0.95\columnwidth}@{}}{\emph{Multi-candidate} (the
    answer is a set): up one tier. \emph{Tie-break} (a second property is
    needed): light $\rightarrow$ medium. \emph{No match}: strong.} \\
    \bottomrule
    \vspace{-0.7cm}
  \end{tabular}

\end{table}

\paragraph{Tier modifiers.} Two modifiers then adjust the base tier. A
\emph{multi-candidate} subtask (``select all'', ``keep track of all valid
candidates'') outputs a set rather than a single item, so an error fans out
to more descendants, and the subtask moves up one tier. A \emph{tie-break}
subtask (``if tied, choose the one with \dots'') needs a second property,
usually molecular weight, so a light subtask becomes medium. A subtask whose
instruction matches no rule is routed to the strong tier, so that unknown
work is never under-provisioned.

\paragraph{Properties.} The router is a pure, offline function of the
instruction text: it makes no model call, adds negligible time to the
critical path, and records an auditable decision (matched property, base
tier, modifiers, final tier) for every subtask. The mapping from tiers to
concrete models is a configuration choice, so a tier can be re-bound to a
newer or cheaper model without changing the rules.

\subsection{Stage 5: Subtasks Deployment (Serverless Orchestration)}
\label{sec:design:compile}
\sys compiles the DAG and the tier assignment into a serverless workflow
expressed as a state machine with a single \emph{parallel} state that has one
branch per subtask. Every branch invokes the same stateless \emph{LLM worker}
function, parameterized with the subtask identifier and its tier. All
branches start together; each worker waits until the outputs of $\pred(s)$
are available, then assembles the prompt, calls the model bound to its tier,
and persists the result. Every subtask therefore starts as soon as its own
dependencies are satisfied, without barriers between levels, and with equal
subtask times the workflow finishes in $D$ rounds, attaining the ideal speedup $S^{*}=N/D$
of \cref{eq:bound}. Only references to intermediate results travel through
the workflow state, which keeps it within the orchestrator's payload limits.
This design needs only a FaaS platform and a workflow orchestrator; our
implementation on AWS Lambda and Step Functions is described in
\cref{sec:method:deploy}.

\subsection{Stage 6: Final Response and Aggregation}
\label{sec:design:final}
The sink subtask $s_{\text{final}}$ acts as the aggregator: its prompt contains
the outputs of all predecessors, and it produces the response
with its explanation (e.g., ``the major product is \dots; the
reaction proceeds via \dots''). An answer extractor turns this response into
the format the task requires, the workflow records the finish time, and
the answer is scored against the reference with the benchmark's checker.

%% file: sections/04-methodology.tex
\section{Methodology}
\label{sec:eval}
We describe the dataset, the configurations we compare, the serverless
deployment, and the metrics we collect.

\subsection{Dataset and Filtering}
\label{sec:dataset}
We draw our workload from the chemistry domain of
\longcot~\cite{motwani2026longcot}. Chemistry problems are instantiated from
compositional templates, each with a fixed dependency structure over its
subproblems, at three difficulty levels. We use all ten templates: two easy
(\textsf{easy1--2}), four medium (\textsf{med1--4}) and four hard
(\textsf{hard1--4}).

\paragraph{Dataset collection.} From a pinned snapshot of the benchmark we
collect 100 tasks, stratified by difficulty (33 easy, 33 medium, 34 hard)
and, within each difficulty, by template with a fixed quota and random seed,
so every DAG shape has at least eight instances and the cohort is exactly
reproducible.

\paragraph{Filtering.} For each task we extract the subproblem texts and
their declared producer--consumer references, and keep the task only if it
passes nine automated checks: the extracted subproblems reassemble to the
original prompt byte-for-byte; the prompt hash and reference answer match the
pinned snapshot; the graph is acyclic and its edges are exactly the declared
dependencies; level assignments and ancestor sets are consistent; and the
shared preamble is preserved for every subtask. All 100 sampled tasks pass,
yielding 910 subtasks and 1{,}011 edges, of which 185 are transitively
redundant (in 25 medium and all 34 hard tasks); we keep them
(\cref{sec:design:dag}).

\paragraph{Structure across difficulty levels.} Easy tasks ($N=5$, $D=4$)
are a chain plus one independent subtask ($N/D=1.25$); medium tasks are the
widest ($N/D=1.89$); hard tasks are the largest but also the deepest
($N=13.4$, $D=8.3$, $N/D=1.57$). \textsf{med4} and \textsf{hard4} share the
same DAG, so difficulty also lies in the subtasks themselves, which is what
Stage~4 captures.

\subsection{Baselines and Configurations}
We compare \sys with two baselines that add one mechanism at a time;
\cref{tab:models} lists the model each configuration uses per tier. \Bzero, the \emph{sequential strong-LLM baseline},
executes the subtasks one at a time in topological order, all with the
strong model. \Aone, the \emph{parallel strong-LLM baseline}, runs the same
serverless workflow as \sys but binds every subtask to the strong model.
\sys runs the same workflow with the tier assignment of Stage~4, using
GPT-5.2 as the strong tier and Gemini 3.1 Pro as the medium tier. For the
light tier we evaluate two models, Claude Sonnet 4.5 (\PSon) and DeepSeek
V4.1 Flash (\PDs), to measure how sensitive the savings are to that choice.
All configurations use the same decomposition, prompts and worker code, so
\Bzero vs.\ \Aone isolates the effect of serverless parallelism, and \Aone
vs.\ \sys the effect of routing.

\subsection{Serverless Deployment}
\label{sec:method:deploy}
Each configuration is an AWS Step Functions Standard workflow (3\,h
execution timeout) in \texttt{us-east-1}. \Aone and \sys use the single
parallel state of Stage~5; \Bzero chains the same worker states
sequentially. Every subtask runs in its own AWS Lambda worker (Python 3.13,
arm64, 512\,MB, 900\,s timeout). The worker loads its predecessors' outputs
from Amazon S3, builds the prompt, calls its model through OpenRouter, writes
its output back to S3, and returns only the object reference. Workers are
pre-warmed before each timed task, so no timed run incurs a cold start.
Transient provider errors are retried up to twice with exponential backoff
(5\,s initial interval); a malformed output is retried once on the same
model and never escalated to a stronger tier, so that the effect of routing
is not masked. Every invocation logs its start and end times, model, and
input and output token counts.

\paragraph{Models.} \Cref{tab:models} lists the models, their roles,
providers and prices, and the settings shared by all of them.

\begin{table}[t]
  \centering
  \footnotesize
  \caption{Models, their tier in each configuration, and prices (USD per
  million tokens), all accessed through OpenRouter.}
  \label{tab:models}
  \setlength{\tabcolsep}{3pt}
  \begin{tabular}{@{}lllrr@{}}
    \toprule
    Model & Role & Provider & Input & Output \\
    \midrule
    GPT-5.2             & strong; all of \Bzero, \Aone & OpenAI    & 1.75 & 14.00 \\
    Gemini 3.1 Pro      & medium                     & Google    & 2.00 & 12.00 \\
    Claude Sonnet 4.5   & light (\PSon)                 & Anthropic & 3.00 & 15.00 \\
    DeepSeek V4.1 Flash & light (\PDs)                  & DeepInfra & 0.14 &  0.42 \\
    \midrule
    \multicolumn{5}{@{}p{0.97\columnwidth}@{}}{Shared settings: low reasoning
    effort; at most 16{,}384 output tokens; strict JSON-schema output;
    provider's default temperature; pinned provider, no fallbacks.} \\
    \bottomrule
  \end{tabular}
  \vspace{-0.3cm}

\end{table}

\subsection{Metrics}
\paragraph{Accuracy.} We report the fraction of tasks whose final answer the
\longcot checker accepts. For reference, the \longcot authors report 10.1\%
accuracy for GPT-5.2 on all 500 chemistry problems~\cite{motwani2026longcot}.
Our cohort also contains easy problems, so absolute values differ.
\paragraph{Latency.} For task $t$ under configuration $c$, the end-to-end
latency and the speedup over \Bzero are
\begin{equation}
  T_c(t) = T^{\text{finish}}_c(t) - T^{\text{start}}_c(t),
  \label{eq:latency}
\end{equation}
\begin{equation}
  S_c = \exp\Big(\frac{1}{K}\sum_{k=1}^{K}\frac{1}{|\mathcal{T}_k|}
        \sum_{t\in\mathcal{T}_k}\ln\frac{T_{\Bzero}(t)}{T_c(t)}\Big),
  \label{eq:speedup}
\end{equation}
a geometric mean of per-task ratios in which each of the $K=10$ templates,
with task set $\mathcal{T}_k$, has equal weight. The latency reduction is
$1-1/S_c$, and we compare the measured $S_c$ with the ideal $S^{*}=N/D$ of
\cref{eq:bound}.
Serverless overhead is $T_c(t)$ minus the critical path of the task's DAG,
with each subtask weighted by its measured model time.

\paragraph{Cost.} The cost of a configuration sums three components:
\begin{align}
  C_{\text{LLM}} &= \textstyle\sum_i \big(n^{\text{in}}_i\,p^{\text{in}}_{m_i}
     + n^{\text{out}}_i\,p^{\text{out}}_{m_i}\big), \label{eq:cllm}\\
  C_{\text{Lambda}} &= \textstyle\sum_j d_j\,M\,p_{\text{GB-s}}
     + J\,p_{\text{req}}, \qquad
  C_{\text{SFN}} = R\,p_{\text{tr}}, \label{eq:cinfra}\\
  C_{\text{total}} &= C_{\text{LLM}} + C_{\text{Lambda}} + C_{\text{SFN}}.
  \label{eq:ctotal}
\end{align}
Model call $i$ uses model $m_i$ with $n^{\text{in}}_i$ input and
$n^{\text{out}}_i$ output tokens (reasoning included) at the prices of
\cref{tab:models}, retries included. Lambda invocation $j$ is billed for
duration $d_j$ at memory $M=0.5$\,GB, with $p_{\text{GB-s}}=\$1.33\times
10^{-5}$ and $p_{\text{req}}=\$2\times10^{-7}$ for each of the $J$
invocations; the $R$ Step Functions state transitions cost
$p_{\text{tr}}=\$2.5\times10^{-5}$ (\texttt{us-east-1}). S3, logging
and warm-up are excluded as negligible.
\paragraph{Routing profile.} For \sys we record the share of subtasks per
tier and how often each modifier fires. The routing rules were developed on 3{,}990
development and reserve subtasks, all of which they match.
Leaderboards reporting LLM performance per task
category~\cite{liang2023helm,chiang2024arena} could inform such rules;
we did not use them here.

Each configuration runs every task once. \Bzero and \Aone ran on the same
day, alternating their order from task to task; \PSon and \PDs each ran as a
separate pass on a later day. Confidence intervals (95\%) come from a
bootstrap stratified by template (10{,}000 resamples) and reflect
variation across tasks, not across runs.

%% file: sections/05-results.tex
\section{Results}
\label{sec:results}
We compare the configurations on latency, cost and accuracy.

\paragraph{Motivation.} Sequential execution pays for the sum of all
subtasks, and a single strong model pays frontier prices for every subtask.
We ask how much of the ideal speedup $S^{*}=N/D$ serverless
parallelism achieves in practice and whether routing shortens latency;
how much routing saves, given that parallelism does not reduce the
number of tokens processed and that a lower tier saves money only if its
model is cheaper per subtask; and whether these savings preserve
accuracy, since an error in a downgraded subtask propagates to its
dependents. \longcot is hard: its authors report 10.1\% accuracy for GPT-5.2
on the 500 chemistry problems~\cite{motwani2026longcot}.

\begin{figure}[h]
  \centering
  \includegraphics[width=\columnwidth]{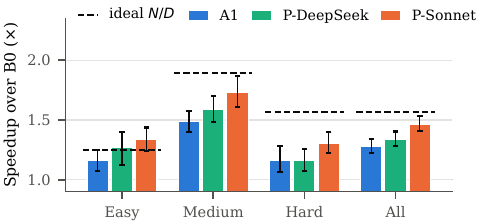}
  \caption{Speedup over \Bzero by difficulty.}
  \Description{Grouped bar chart of speedup over B0 for A1, P-DeepSeek and
  P-Sonnet at each difficulty level, with dashed lines at the ideal N/D.
  Medium tasks gain most, up to 1.73x for P-Sonnet; P-Sonnet is fastest at
  every level.}
  \label{fig:speedup}
  \vspace{-0.3cm}

\end{figure}

\begin{figure}[b]
  \centering
  \includegraphics[width=\columnwidth]{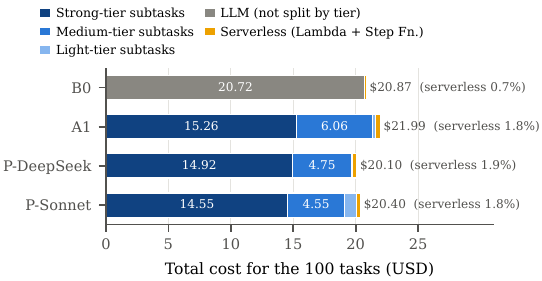}
  \caption{Cost breakdown of the 100 tasks by router tier and serverless layer.}
  \Description{Horizontal stacked bars of total cost. B0: 20.72 USD of LLM
  cost plus 0.7\% serverless, 20.87 in total. A1: strong-tier subtasks 15.26,
  medium 6.06, light 0.27, total 21.99 with 1.8\% serverless. P-DeepSeek:
  14.92, 4.75, 0.04, total 20.10. P-Sonnet: 14.55, 4.55, 0.93, total 20.40.}
  \label{fig:cost}
  \vspace{-0.3cm}

\end{figure}

\paragraph{Approach.} We run \Bzero, \Aone, \PDs and \PSon on the 100 tasks.
For \emph{latency}, we measure each task's end-to-end latency
(\cref{eq:latency}) and serverless overhead, and compute the speedup over
\Bzero (\cref{eq:speedup}); \cref{tab:summary} summarizes the four
configurations, and \cref{fig:speedup} plots their speedup by difficulty
level against the ideal $S^{*}$. For \emph{cost}, we compute each task's cost
from logged tokens, billed Lambda time and Step Functions transitions
(\cref{eq:ctotal}); \cref{fig:cost} stacks the total cost of each
configuration by router tier, where \Aone's bars show what GPT-5.2 cost on
the same subtasks, and by serverless layer, and \cref{tab:costdetail} lists
the tokens and cost per subtask of each model in each tier. For
\emph{accuracy}, we score every final answer with the \longcot checker and
report the number of solved tasks with 95\% confidence intervals in
\cref{tab:summary}.

\begin{table}[t]
  \centering
  \footnotesize
  \caption{Results over the 100 tasks (speedup: geometric mean, 95\% CI).}
  \label{tab:summary}
  \setlength{\tabcolsep}{2.2pt}
  \begin{tabular}{@{}lcccc@{}}
    \toprule
    Config. & Correct & Median latency & Speedup vs.\ \Bzero & Cost (vs.\ \Aone) \\
    \midrule
    \Bzero & 16/100 & 155.8\,s & 1.00$\times$ & \$20.87 ($-$5.1\%) \\
    \Aone  & 15/100 & 124.6\,s & 1.28$\times$ [1.23, 1.34] & \$21.99 \\
    \PDs   & 15/100 & 125.2\,s & 1.34$\times$ [1.28, 1.40] & \$20.10 ($-$8.6\%) \\
    \PSon  & 16/100 & 112.1\,s & 1.47$\times$ [1.41, 1.53] & \$20.40 ($-$7.2\%) \\
    \bottomrule
  \end{tabular}
\end{table}

\subsection{End-to-End Latency and Speedup}
\label{sec:res:latency}

\emph{Serverless parallelism alone reduces latency by
22\%.} \Aone is $1.28\times$ faster than \Bzero overall, lowering the median task latency from 156\,s to
125\,s. The gain follows the structure of the tasks: it is largest for medium tasks ($1.49\times$), whose
graphs are the widest, and smallest for easy and hard tasks ($1.16\times$
and $1.17\times$), which are dominated by long chains. Across templates,
the measured speedup correlates with $N/D$ (Spearman $\rho=0.81$, $p<0.01$
over the 10 templates),
but it reaches on average only 86\% of the ideal, and 76 of 99 tasks fall
below it, because unequal subtask times lengthen the critical path (one task
is excluded because the LLM returned no answer for it). The serverless layer is not the bottleneck: Lambda and Step
Functions add 1.4--3.4\,s per task, 1.1--2.4\% of the latency, with no
cold starts.

\emph{Routing further reduces latency.} \PSon is $1.47\times$ faster than
\Bzero (a 32\% reduction) and $1.14\times$ faster than \Aone [1.08, 1.21]
at every level; it reaches 98\% of the
ideal speedup on average and exceeds it on 37 tasks, because faster models
shorten the critical path. \PDs is $1.34\times$ faster than \Bzero,
but its gain over \Aone ($1.05\times$ [0.99, 1.10]) is not significant.

\subsection{Cost Breakdown and Routing Savings}
\label{sec:res:cost}

\emph{LLM tokens dominate the cost; the serverless
layer costs less than 2\%.} The LLM accounts for 98\% or more of the cost
in every configuration. Within it, output tokens, 97\% of
which are reasoning tokens, make up 83\% of the cost at list prices. The
serverless layer costs \$0.15 for \Bzero (0.7\% of the total) and
\$0.36--0.40 for the parallel configurations (1.8--1.9\%): per run, 910
Lambda invocations billed for 51--54K seconds cost \$0.34--0.37, and 1{,}010
Step Functions state transitions cost \$0.025. Parallel
execution triples the Lambda cost because all workers start together and
are billed while they wait: 67\% of the billed Lambda time is spent waiting
for predecessors. Starting each worker only when its inputs are ready would
remove this waste, but save at most 1.2\% of the total cost.

\emph{Parallelism does not reduce cost, and routing reduces it by 7--9\%.}
\Aone costs 5\% more than \Bzero, from run-to-run variation in generated
tokens and the billed waiting time. Routing lowers the cost to \$20.10 for \PDs and \$20.40 for \PSon,
8.6\% and 7.2\% less than \Aone, and 3.7\% and 2.2\% less than \Bzero.

\emph{The savings come from the medium tier and are bounded by the strong
tier.} The router sends 54\% of the subtasks to the strong tier, 37\% to the
medium tier and 9\% to the light tier (3--12\% depending on difficulty);
every subtask
matched a rule, the multi-candidate modifier fired 32 times (all in easy
tasks) and the tie-break modifier never fired. Strong-tier subtasks are also
the heaviest (about 1{,}800 vs.\ 760 output tokens for medium ones),
so GPT-5.2 still accounts for 73--76\% of the LLM cost. Most savings come from the medium tier,
where Gemini 3.1 Pro costs \$0.013--0.014 per subtask against \$0.018 for
GPT-5.2, a 22--25\% reduction.

\begin{table}[t]
  \centering
  \footnotesize
  \caption{LLM tokens and cost per subtask by router tier. Cost rel.\ to
  \Aone: cost per subtask divided by \Aone's cost on the same subtasks
  (\Aone{} = 1.00). Strong-tier differences are run-to-run variation, since
  all configurations use GPT-5.2 there.}
  \label{tab:costdetail}
  \setlength{\tabcolsep}{2.2pt}
  \begin{tabular}{@{}lrrrr@{}}
    \toprule
     & \multicolumn{2}{c}{Tokens / subtask} & & Cost rel.\\
    \cmidrule(lr){2-3}
    Model (pipeline) & In & Out & \$/subtask & to \Aone \\
    \midrule
    \multicolumn{5}{@{}l}{\emph{Light tier (78 subtasks)}} \\
    GPT-5.2 (\Aone)             &     450 &     190 & 0.0034 & 1.00 \\
    DeepSeek V4.1 Flash (\PDs)  &     450 & 1{,}030 & 0.0005 & 0.15 \\
    Claude Sonnet 4.5 (\PSon)   &     650 &     670 & 0.0120 & 3.52 \\
    \midrule
    \multicolumn{5}{@{}l}{\emph{Medium tier (338 subtasks)}} \\
    GPT-5.2 (\Aone)             & 1{,}710 & 1{,}070 & 0.0179 & 1.00 \\
    Gemini 3.1 Pro (\PDs)       & 2{,}150 &     810 & 0.0141 & 0.78 \\
    Gemini 3.1 Pro (\PSon)      & 2{,}150 &     760 & 0.0135 & 0.75 \\
    \midrule
    \multicolumn{5}{@{}l}{\emph{Strong tier (494 subtasks)}} \\
    GPT-5.2 (\Aone)             & 2{,}230 & 1{,}920 & 0.0309 & 1.00 \\
    GPT-5.2 (\PDs)              & 2{,}220 & 1{,}880 & 0.0302 & 0.98 \\
    GPT-5.2 (\PSon)             & 2{,}220 & 1{,}830 & 0.0295 & 0.95 \\
    \bottomrule
  \end{tabular}
  \vspace{-0.3cm}
\end{table}

\emph{A tier saves money only if its model is cheaper per subtask.} On the
light tier, DeepSeek V4.1 Flash costs \$0.0005 per subtask, 85\% less than
GPT-5.2, whereas Claude Sonnet 4.5 costs \$0.012, $3.5\times$ more: it
generates about $3.5\times$ more output tokens than GPT-5.2 on these subtasks
(670 vs.\ 190 per subtask) at a higher price per token. Tiers must therefore be bound to models by measured cost
per subtask rather than by reputation. Because the light tier covers only
9\% of the subtasks, both variants still save money overall.

\subsection{Accuracy Across Configurations}
\label{sec:res:accuracy}
\emph{Neither parallelism nor routing measurably
changes accuracy.} All four configurations solve 15 or 16 of the 100 tasks,
with overlapping 95\% confidence intervals; none solves a
hard task, so the comparison rests on the 66 easy and medium tasks. \Bzero solves 16 of the 100 tasks (16\%), above the 10.1\%
reference because our cohort includes easy tasks. The differences are
within run-to-run noise: \Bzero and \Aone, with the same model, disagree on
11 tasks.

\paragraph{Limitations.} Each configuration ran once, and the \sys variants
ran on different days from the baselines, so their comparison with \Aone is
not fully controlled; the routing gains, especially \PDs's, are close to
run-to-run variation and should be read as preliminary. We use the
decomposition that each \longcot problem declares, which overstates what an
LLM decomposition agent would achieve. The routing rules are written for
\longcot's chemistry instructions, and unmatched instructions fall back to the
strong tier, so on a new domain \sys reduces to \Aone until rules for that
domain exist. All workers start together and wait while billed, and all
models run at low reasoning effort, which likely lowers accuracy on hard
tasks. Finally, we study one of \longcot's five domains.

%% file: sections/06-conclusion.tex
\section{Conclusion}
\label{sec:conclusion}
Decomposed LLM tasks are usually run one subtask at a time on a single
strong model, which makes them slow and expensive. \sys runs independent
subtasks in parallel as a serverless workflow and sends each subtask to a
strong, medium or lightweight LLM according to the computation it performs.
On 100 \longcot chemistry tasks, running subtasks in parallel cuts latency
by 22\%. Routing simpler subtasks to cheaper models raises the speedup over
sequential execution to $1.47\times$ and lowers cost by 7--9\% compared with
parallel execution, and by 2--4\% compared with sequential execution, while
solving about as many tasks. The serverless layer adds less than 2\% to
cost and at most 2.4\% to latency. These results come from one run per configuration on the
benchmark's own decomposition. Future work will repeat the runs on more
domains, add an LLM decomposition agent, start each worker only when its
inputs are ready, and use confidence-aware routing.

%% file: main.bbl

\begin{thebibliography}{20}


\ifx \showCODEN    \undefined \def \showCODEN     #1{\unskip}     \fi
\ifx \showISBNx    \undefined \def \showISBNx     #1{\unskip}     \fi
\ifx \showISBNxiii \undefined \def \showISBNxiii  #1{\unskip}     \fi
\ifx \showISSN     \undefined \def \showISSN      #1{\unskip}     \fi
\ifx \showLCCN     \undefined \def \showLCCN      #1{\unskip}     \fi
\ifx \shownote     \undefined \def \shownote      #1{#1}          \fi
\ifx \showarticletitle \undefined \def \showarticletitle #1{#1}   \fi
\ifx \showURL      \undefined \def \showURL       {\relax}        \fi
\providecommand\bibfield[2]{#2}
\providecommand\bibinfo[2]{#2}
\providecommand\natexlab[1]{#1}
\providecommand\showeprint[2][]{arXiv:#2}
\makeatletter
\@ifundefined{NAT@parse@date}{}{\let\NAT@parse@date@orig\NAT@parse@date}
\@ifundefined{NAT@parse@date}{}{\def\NAT@parse@date#1#2#3#4#5#6@@{\NAT@parse@date@orig#1#2#3#4#5#6@@\def\NAT@tempyear{0000}\def\NAT@tempexlab{{?}}\ifx\NAT@year\NAT@tempyear\ifx\NAT@exlab\NAT@tempexlab\def\NAT@date{[n.\,d.]}\else\edef\NAT@date{[n.\,d.]\NAT@exlab}\fi\fi}}
\makeatother

\bibitem[{AWS}(2026)]%
        {aws-stepfunctions}
\bibfield{author}{\bibinfo{person}{{AWS}}.} \bibinfo{year}{2026}\natexlab{}.
\newblock \bibinfo{title}{{AWS Step Functions} Developer Guide}.
\newblock
  \bibinfo{howpublished}{\url{https://docs.aws.amazon.com/step-functions/}}.
\newblock
\newblock
\shownote{Accessed September 2026}.


\bibitem[Barrak(2025)]%
        {barrak2025traceability}
\bibfield{author}{\bibinfo{person}{Amine Barrak}.}
  \bibinfo{year}{2025}\natexlab{}.
\newblock \showarticletitle{Traceability and Accountability in Role-Specialized
  Multi-Agent {LLM} Pipelines}. In \bibinfo{booktitle}{\emph{Proceedings of the
  40th IEEE/ACM International Conference on Automated Software Engineering
  Workshops (ASEW)}}.
\newblock
\newblock
\shownote{arXiv:2510.07614}.


\bibitem[Barrak(2026)]%
        {barrak2026gradsharding}
\bibfield{author}{\bibinfo{person}{Amine Barrak}.}
  \bibinfo{year}{2026}\natexlab{}.
\newblock \showarticletitle{Shard the Gradient, Scale the Model: Serverless
  Federated Aggregation via Gradient Partitioning}.
\newblock \bibinfo{journal}{\emph{arXiv preprint arXiv:2604.22072}}
  (\bibinfo{year}{2026}).
\newblock


\bibitem[Barrak et~al\mbox{.}(2025)]%
        {barrak2025cargo}
\bibfield{author}{\bibinfo{person}{Amine Barrak} {et~al\mbox{.}}}
  \bibinfo{year}{2025}\natexlab{}.
\newblock \showarticletitle{{CARGO}: A Framework for Confidence-Aware Routing
  of Large Language Models}. In \bibinfo{booktitle}{\emph{Proceedings of the
  International Conference on Collaborative Advances in Software and Computing
  (CASCON)}}.
\newblock
\newblock
\shownote{arXiv:2509.14899}.


\bibitem[Brent(1974)]%
        {brent1974parallel}
\bibfield{author}{\bibinfo{person}{Richard~P. Brent}.}
  \bibinfo{year}{1974}\natexlab{}.
\newblock \showarticletitle{The Parallel Evaluation of General Arithmetic
  Expressions}.
\newblock \bibinfo{journal}{\emph{J. ACM}} \bibinfo{volume}{21},
  \bibinfo{number}{2} (\bibinfo{year}{1974}), \bibinfo{pages}{201--206}.
\newblock


\bibitem[Carver et~al\mbox{.}(2020)]%
        {carver2020wukong}
\bibfield{author}{\bibinfo{person}{Benjamin Carver} {et~al\mbox{.}}}
  \bibinfo{year}{2020}\natexlab{}.
\newblock \showarticletitle{Wukong: A Scalable and Locality-Enhanced Framework
  for Serverless Parallel Computing}. In \bibinfo{booktitle}{\emph{Proceedings
  of the ACM Symposium on Cloud Computing (SoCC)}}.
\newblock
\href{https://doi.org/10.1145/3419111.3421286}{doi:\nolinkurl{10.1145/3419111.3421286}}


\bibitem[Chen et~al\mbox{.}(2023)]%
        {chen2023frugalgpt}
\bibfield{author}{\bibinfo{person}{Lingjiao Chen} {et~al\mbox{.}}}
  \bibinfo{year}{2023}\natexlab{}.
\newblock \showarticletitle{{FrugalGPT}: How to Use Large Language Models While
  Reducing Cost and Improving Performance}.
\newblock \bibinfo{journal}{\emph{arXiv preprint arXiv:2305.05176}}
  (\bibinfo{year}{2023}).
\newblock


\bibitem[Chen et~al\mbox{.}(2025)]%
        {chen2025llmselector}
\bibfield{author}{\bibinfo{person}{Lingjiao Chen} {et~al\mbox{.}}}
  \bibinfo{year}{2025}\natexlab{}.
\newblock \showarticletitle{Optimizing Model Selection for Compound {AI}
  Systems}.
\newblock \bibinfo{journal}{\emph{arXiv preprint arXiv:2502.14815}}
  (\bibinfo{year}{2025}).
\newblock


\bibitem[Chiang et~al\mbox{.}(2024)]%
        {chiang2024arena}
\bibfield{author}{\bibinfo{person}{Wei-Lin Chiang} {et~al\mbox{.}}}
  \bibinfo{year}{2024}\natexlab{}.
\newblock \showarticletitle{Chatbot Arena: An Open Platform for Evaluating
  {LLMs} by Human Preference}. In \bibinfo{booktitle}{\emph{International
  Conference on Machine Learning (ICML)}}.
\newblock


\bibitem[Dziri et~al\mbox{.}(2023)]%
        {dziri2023faith}
\bibfield{author}{\bibinfo{person}{Nouha Dziri} {et~al\mbox{.}}}
  \bibinfo{year}{2023}\natexlab{}.
\newblock \showarticletitle{Faith and Fate: Limits of Transformers on
  Compositionality}. In \bibinfo{booktitle}{\emph{Advances in Neural
  Information Processing Systems (NeurIPS)}}.
\newblock


\bibitem[Fu et~al\mbox{.}(2024)]%
        {fu2024serverlessllm}
\bibfield{author}{\bibinfo{person}{Yao Fu} {et~al\mbox{.}}}
  \bibinfo{year}{2024}\natexlab{}.
\newblock \showarticletitle{{ServerlessLLM}: Low-Latency Serverless Inference
  for Large Language Models}. In \bibinfo{booktitle}{\emph{USENIX Symposium on
  Operating Systems Design and Implementation (OSDI)}}.
\newblock


\bibitem[Jonas et~al\mbox{.}(2019)]%
        {jonas2019cloud}
\bibfield{author}{\bibinfo{person}{Eric Jonas} {et~al\mbox{.}}}
  \bibinfo{year}{2019}\natexlab{}.
\newblock \showarticletitle{Cloud Programming Simplified: A {Berkeley} View on
  Serverless Computing}.
\newblock \bibinfo{journal}{\emph{arXiv preprint arXiv:1902.03383}}
  (\bibinfo{year}{2019}).
\newblock


\bibitem[Khot et~al\mbox{.}(2023)]%
        {khot2023decomposed}
\bibfield{author}{\bibinfo{person}{Tushar Khot} {et~al\mbox{.}}}
  \bibinfo{year}{2023}\natexlab{}.
\newblock \showarticletitle{Decomposed Prompting: A Modular Approach for
  Solving Complex Tasks}. In \bibinfo{booktitle}{\emph{International Conference
  on Learning Representations (ICLR)}}.
\newblock


\bibitem[Kim et~al\mbox{.}(2024)]%
        {kim2024llmcompiler}
\bibfield{author}{\bibinfo{person}{Sehoon Kim} {et~al\mbox{.}}}
  \bibinfo{year}{2024}\natexlab{}.
\newblock \showarticletitle{An {LLM} Compiler for Parallel Function Calling}.
  In \bibinfo{booktitle}{\emph{International Conference on Machine Learning
  (ICML)}}.
\newblock


\bibitem[Liang et~al\mbox{.}(2023)]%
        {liang2023helm}
\bibfield{author}{\bibinfo{person}{Percy Liang} {et~al\mbox{.}}}
  \bibinfo{year}{2023}\natexlab{}.
\newblock \showarticletitle{Holistic Evaluation of Language Models}.
\newblock \bibinfo{journal}{\emph{Transactions on Machine Learning Research}}
  (\bibinfo{year}{2023}).
\newblock


\bibitem[Lin et~al\mbox{.}(2024)]%
        {lin2024parrot}
\bibfield{author}{\bibinfo{person}{Chaofan Lin} {et~al\mbox{.}}}
  \bibinfo{year}{2024}\natexlab{}.
\newblock \showarticletitle{Parrot: Efficient Serving of {LLM}-based
  Applications with Semantic Variable}. In \bibinfo{booktitle}{\emph{USENIX
  Symposium on Operating Systems Design and Implementation (OSDI)}}.
\newblock


\bibitem[Motwani et~al\mbox{.}(2026)]%
        {motwani2026longcot}
\bibfield{author}{\bibinfo{person}{Sumeet~Ramesh Motwani} {et~al\mbox{.}}}
  \bibinfo{year}{2026}\natexlab{}.
\newblock \showarticletitle{{LongCoT}: Benchmarking Long-Horizon
  Chain-of-Thought Reasoning}.
\newblock \bibinfo{journal}{\emph{arXiv preprint arXiv:2604.14140}}
  (\bibinfo{year}{2026}).
\newblock


\bibitem[Ong et~al\mbox{.}(2024)]%
        {ong2024routellm}
\bibfield{author}{\bibinfo{person}{Isaac Ong} {et~al\mbox{.}}}
  \bibinfo{year}{2024}\natexlab{}.
\newblock \showarticletitle{{RouteLLM}: Learning to Route {LLMs} with
  Preference Data}.
\newblock \bibinfo{journal}{\emph{arXiv preprint arXiv:2406.18665}}
  (\bibinfo{year}{2024}).
\newblock


\bibitem[Snell et~al\mbox{.}(2025)]%
        {snell2025testtime}
\bibfield{author}{\bibinfo{person}{Charlie Snell} {et~al\mbox{.}}}
  \bibinfo{year}{2025}\natexlab{}.
\newblock \showarticletitle{Scaling {LLM} Test-Time Compute Optimally Can be
  More Effective than Scaling Model Parameters}. In
  \bibinfo{booktitle}{\emph{International Conference on Learning
  Representations (ICLR)}}.
\newblock


\bibitem[Zaharia et~al\mbox{.}(2024)]%
        {zaharia2024compound}
\bibfield{author}{\bibinfo{person}{Matei Zaharia} {et~al\mbox{.}}}
  \bibinfo{year}{2024}\natexlab{}.
\newblock \bibinfo{title}{The Shift from Models to Compound {AI} Systems}.
\newblock \bibinfo{howpublished}{BAIR Blog,
  \url{https://bair.berkeley.edu/blog/2024/02/18/compound-ai-systems/}}.
\newblock


\end{thebibliography}
